\documentclass[aps,prd,reprint,superscriptaddress,nofootinbib,longbibliography]{revtex4-2}

\usepackage{caption}
\usepackage
  [leftcaption]
  {sidecap}

\usepackage{floatpag}

\usepackage{scalerel}

\usepackage{enumitem}
\setlist[enumerate,1]{
  label=\textbf{\textup{(\roman*)}},
  widest=iii, leftmargin=*, labelsep=4pt
}
\setlist[enumerate,2]{label=\textbf{\textup{(\alph*)}}}
\setlist{
  topsep=1pt,
  itemsep=-2pt,
  leftmargin=.5cm,
  before=\leavevmode
}

\NewCommandCopy{\oldparagraph}{\paragraph}
\RenewDocumentCommand{\paragraph}{s t{!} O{#4} m}{%
  \IfBooleanTF{#1}
    {\IfBooleanTF{#2}{\oldparagraph*{#4}}{\oldparagraph*{#4.}}}
    {\IfBooleanTF{#2}{\oldparagraph[#3]{#4}}{\oldparagraph[#3]{#4.}}}%
}

\ifdefined\IfDocumentMetadataTF
  \providecommand{\IfDocumentMetadataT}[1]{\IfDocumentMetadataTF{#1}{}}
  \providecommand{\IfDocumentMetadataF}[1]{\IfDocumentMetadataTF{}{#1}}
\fi

\usepackage[T1]{fontenc}
\usepackage{lmodern}
\usepackage{anyfontsize}

\usepackage{multirow}
\usepackage{hhline}

\usepackage{tabularray}
\usepackage{tabularx}
\usepackage{array}
\UseTblrLibrary{booktabs}

\usepackage{float}
\usepackage{graphicx}

\usepackage{adjustbox}
\usepackage{tcolorbox}

\newtcolorbox{standout}{
  colback=gray!15,
  boxrule=0pt,
  left=.3cm,
  right=.3cm,
  top=.18cm,
  bottom=.18cm,
  boxsep=0pt
}

\usepackage{amsmath}
\allowdisplaybreaks
\usepackage{mathtools}
\usepackage{amssymb}
\usepackage{amsthm}
\usepackage{xfrac}
\usepackage{stmaryrd} 
\usepackage{stackengine} 
\usepackage[safe]{tipa} 
\usepackage{centernot}
\usepackage[
  cal=euler,
  scr=dutchcal
]
 {mathalpha} 

 \newcommand{\bracket}[3]{%
  \stretchleftright
    {#1}
    {%
      \ensurestackMath{\addstackgap[1pt]{#2}}%
      \vrule width 0pt depth 2pt height 0pt
    }
    {#3}%
} 

\theoremstyle{plain}
\newtheorem{theorem}{Theorem}

\newtheorem{corollary}[theorem]{Corollary}
\theoremstyle{definition}

\theoremstyle{remark}

\usepackage[
  colorlinks=true,
  linkcolor=darkgreen,
  citecolor=darkgreen,
  urlcolor=darkgreen
]{hyperref}
\hypersetup{
  pdftitle={The Ultimate Brane Scan -- Branes, U-Duality and Supergravity from One Principle on Superspace},
  pdfauthor={Grigorios Giotopoulos, Hisham Sati, and Urs Schreiber}
}
\usepackage{xurl} 

\usepackage{cleveref}
\crefname{equation}{}{}
\crefname{section}{Sec.}{Secs.}
\crefname{subsection}{Sec.}{Secs.}
\crefname{subsubsection}{Sec.}{Secs.}
\crefname{definition}{Def.}{Defs.}
\crefname{theorem}{Thm.}{Thms.}
\crefname{corollary}{Cor.}{Cors.}
\crefname{lemma}{Lem.}{Lems.}
\crefname{proposition}{Prop.}{Props.}
\crefname{remark}{Rem.}{Rems.}
\crefname{notation}{Ntn.}{Ntns.}
\crefname{fact}{Fact}{Facts}
\crefname{example}{Ex.}{Exs.}
\crefname{figure}{Fig.}{Figs.}
\crefname{table}{Table}{Tables}
\crefname{footnote}{ftn.}{ftns.}
\Crefname{footnote}{Ftn.}{Ftns.}
\crefname{item}{item}{items}
\Crefname{item}{Item}{Items}

\usepackage{tikz}
\usetikzlibrary{
  cd,
  calc,
  nfold,
  arrows.meta,
  backgrounds,
  decorations, positioning, 
  decorations.pathmorphing, 
}

\tikzcdset{
  arrow style=tikz, 
  diagrams={
    cramped,
    baseline=
    {([yshift=-2pt]current bounding box.center)},
    >={
      Computer Modern Rightarrow[
        length=4pt, width=4pt
      ]
    },
    hook/.style={
      {Hooks[right, length=2pt, width=8pt]}->
    },
    hook'/.style={
      {Hooks[left, length=2pt, width=8pt]}->
    },
    shorten=0pt,
  }
}

\usepackage{xcolor}
\definecolor{darkblue}{rgb}{0.05,0.25,0.65}
\definecolor{darkgreen}{RGB}{20,140,10}
\definecolor{lightgray}{rgb}{0.9,0.9,0.9}
\definecolor{darkorange}{RGB}{200,100,5}
\definecolor{darkyellow}{rgb}{.91,.91,0}
\definecolor{lightpurple}{RGB}{225, 220, 185}

\let\originalsslash\sslash
\renewcommand{\sslash}{\mathord{\originalsslash}}

\makeatletter
\newcommand{\cpt}{\mathpalette\cpt@inner\relax}
\newcommand{\cpt@inner}[2]{%
  \scalebox{0.5}[0.9]{$#1\cup$}
  #1\{\infty\}
}
\makeatother

\makeatletter
\newcommand{\plus}{\mathpalette\sqcpt@inner\relax}
\newcommand{\sqcpt@inner}[2]{%
  \scalebox{0.5}[0.9]{$#1\sqcup$}
  #1\{\infty\}
}
\makeatother

\tikzset{
  snake left/.style={
    rounded corners,
    to path={
      let \p1 = (\tikztostart.east),
          \p2 = (\tikztotarget.west),
          \p3 = ($(\p1)!0.5!(\p2)$),
          \n1 = {8pt} 
      in
      (\p1)
      -- (\x1 + \n1, \y1)
      -- (\x1 + \n1, \y3)
      -- (\x2 - \n1, \y3) \tikztonodes
      -- (\x2 - \n1, \y2)
      -- (\p2)
    }
  }
}

\tikzset{
  uphordown/.style={
    rounded corners,
    to path={
      let \p1 = (\tikztostart.north),
          \p2 = (\tikztotarget.north),
          \n1 = {max(\y1,\y2) + 8pt}
      in
      (\p1)
      -- (\x1, \n1)
      -- (\x2, \n1) \tikztonodes 
      -- (\p2)
    }
  }
}

\tikzset{
  downhorup/.style={
    rounded corners,
    to path={
      let \p1 = (\tikztostart.south),
          \p2 = (\tikztotarget.south),
          \n1 = {min(\y1,\y2) - 8pt}
      in
      (\p1)
      -- (\x1, \n1)
      -- (\x2, \n1) \tikztonodes 
      -- (\p2)
    }
  }
}

\tikzset{
  rightvertleft/.style={
    rounded corners,
    to path={
      let \p1 = (\tikztostart.east),
          \p2 = (\tikztotarget.east),
          \n1 = {max(\x1,\x2) + 8pt}
      in
      (\p1)
      -- (\n1, \y1)
      -- (\n1, \y2) \tikztonodes 
      -- (\p2)
    }
  }
}

\tikzset{
  leftvertright/.style={
    rounded corners,
    to path={
      let \p1 = (\tikztostart.west),
          \p2 = (\tikztotarget.west),
          \n1 = {min(\x1,\x2) - 8pt}
      in
      (\p1)
      -- (\n1, \y1)
      -- (\n1, \y2) \tikztonodes 
      -- (\p2)
    }
  }
}

\newcommand{\inlinetikzcd}[1]{\begin{tikzcd}[sep=small, ampersand replacement=\&]#1\end{tikzcd}}

\newcommand{\R}{\mathbb{R}}

\makeatletter
\newcommand{\mathcolorbox}[2]{\mathpalette{\@mathcolorbox{#1}}{#2}}
\newcommand{\@mathcolorbox}[3]{\colorbox{#1}{$\m@th#2#3$}}
\makeatother
\definecolor{reduceblue}{HTML}{145978}
\definecolor{obstruct}{HTML}{933D19}

\newcommand{\CE}{\mathrm{CE}}
\newcommand{\Spin}{\mathrm{Spin}}
\newcommand{\diff}{\mathrm d}
\newcommand{\flux}{\mathfrak{flux}}

\newcommand{\NYUAD}{Mathematics Program and Center for Quantum and Topological Systems (CQTS),\\
 New York University Abu Dhabi, UAE}
\newcommand{\Courant}{The Courant Institute of Mathematical Sciences, New York University, New York, USA}

\newcommand{\PfScan}{Thms.~3.11 and~6.4}
\newcommand{\PfVanishing}{Prop.~3.16}
\newcommand{\PfBouquet}{Thm.~4.1}
\newcommand{\PfStringBranch}{Prop.~4.6}
\newcommand{\PfInternal}{Prop.~3.6}
\newcommand{\PfNine}{Ex.~5.3}
\newcommand{\PfNumbers}{Prop.~5.4}
\newcommand{\PfUDuality}{Thm.~8.1 and Prop.~8.2}
\newcommand{\PfESeven}{Prop.~8.3}
\newcommand{\PfScalars}{Thm.~8.4, Cor.~8.5, Prop.~8.6}
\newcommand{\PfCurrents}{Prop.~8.7}
\newcommand{\PfFive}{Prop.~7.1 and Thm.~7.2}
\newcommand{\PfSixth}{Prop.~7.5}
\newcommand{\PfPartner}{Prop.~7.6}
\newcommand{\PfCurved}{Prop.~10.2 and Cor.~10.3}
\newcommand{\PfGraviton}{Prop.~10.6}

\begin{document}

\setlength{\abovedisplayskip}{3.5pt}
\setlength{\belowdisplayskip}{3.5pt}
\setlength{\abovedisplayshortskip}{-5pt}
\setlength{\belowdisplayshortskip}{3pt}

\title{{\Large The Ultimate Brane Scan}\texorpdfstring{\\[2pt]}{ -- }
  Branes, U-Duality and Supergravity from One Principle on Superspace}


\author{Grigorios Giotopoulos}
\email{gg2658@nyu.edu}
\affiliation{\NYUAD}
\author{Hisham Sati}
\email{hsati@nyu.edu}
\affiliation{\NYUAD}
\affiliation{\Courant}
\author{Urs Schreiber}
\email{us13@nyu.edu}
\affiliation{\NYUAD}

\begin{abstract}
The \emph{old brane scan} classified branes in the cohomology of super-tangent space, but it missed all those with gauge fields on their worldvolume. The \emph{brane bouquet} showed that the missing branes appear when admitting higher categorical forms of supersymmetry. Here we bring this idea to its conclusion: For all maximal supersymmetries from 11D down to the superpoint, the higher gauge principle applied to superspace gives a provably complete brane scan/bouquet that implies and unifies (i) the Borcherds hierarchies of fluxes, (ii) their hidden U-duality symmetries, and (iii) the classification of supergravity scalars by their coset spaces. We close by highlighting how the implied super-form Bianchi identities preconfigure the supergravity equations of motion and hence the generalization to curved spacetimes.
\end{abstract}
\maketitle

\section
{Introduction}
\label{sec:intro}

A general formulation of M-theory~\cite{Duff99} is still missing. In Duff's words, the task is to ``take the Mystery out of M-theory, while keeping the Magic and the Membranes''~\cite[\S 6]{Duff96}, cf.~\cite{Witten98}. What is known with some certainty is its low-energy limit, eleven-dimensional supergravity~\cite{CJS,Witten95}, with its branes, fluxes and dualities. These have been found by separate routes.

\paragraph
{Branes}
The Green--Schwarz-type super $p$-branes are controlled by their super Wess--Zumino (WZ) terms $F_{p+2}$: Lorentz-invariant closed $(p+2)$-forms made from the supercoframe
\begin{equation}
 \label{eq:torsion}
 \begin{alignedat}{3}
   & \{e^a\}_{a=0}^{d}\,,
   \;\;\;\;
   &
   \diff e^a &= \overline\psi\, \Gamma^a\psi
   \\
   &
   \{\psi^\alpha\}_{\alpha=1}^{N}\,,
   \;\;\;\;
   &
   \diff\psi^\alpha  &= 0
 \end{alignedat}
\end{equation}
of super-Minkowski spacetime $\mathbb{R}^{1,d\vert\mathbf{N}}$.
Their cohomology classes
\begin{equation}
\label
{ClassesInInvariantCECohomology}
  \bracket[{F_{p+2}}]
  \;\in\;
  H^\bullet\bracket({
  \mathrm{CE}\bracket({
    \mathbb{R}^{1,d\vert\mathbf{N}}
  })
  ^{\mathrm{Spin}(1,d)}
  })
\end{equation}
constitute the \emph{old brane scan}~\cite{AETW,AT}. Here $\CE(-)$ denotes the \emph{Chevalley--Eilenberg algebra} of forms (reviewed in~\cite[p.~6]{FSS19}), generated by the supercoframe with the differential \cref{eq:torsion}.
The old brane scan finds the superstrings and the supermembrane~\cite{BST}, but it misses all branes with (higher) gauge fields on their worldvolume, such as the D$p$-branes for $p>0$ and the M5-brane.

What it misses is clearly visible in 11D, where the invariant forms
\begin{equation}
 \label{eq:bilinears}
 \begin{aligned}
 G_4^{(0)}
 &:=
 \tfrac{1}{2}
 \bracket({
   \overline{\psi}\,\Gamma_{ab}\,\psi
 })\, e^{a} e^{b}
 \,,
 \\
 G_7^{(0)}
 &:=
 \tfrac{1}{5!}
 \bracket({
   \overline{\psi}\,\Gamma_{a_1\cdots a_5}\,\psi
 })\, e^{a_1}\cdots e^{a_5}
 \end{aligned}
\end{equation}
satisfy, by the Fierz identities~\cite{NOF86,DF} (cf.~\cite[Prop.~2.1]{FSS17}),
\begin{equation}
 \label{eq:m}
 \diff G_4^{(0)}=0
 \,,\qquad
 \diff G_7^{(0)}
   =
 \tfrac{1}{2}
   G_4^{(0)}
   G_4^{(0)}
   \mathrlap{\,.}
\end{equation}
The first equation gives the WZ term of the M2-brane. The second is invisible to the old brane scan, since $G_7^{(0)}$ is not closed, and yet it carries the M5-brane: On the extension of superspace by a 3-form $H_3$ with $\diff H_3 = G_4^{(0)}$ it says that
\begin{equation}
 \label{eq:m5}
 \diff\bracket({
   G_7^{(0)}
     -
   \tfrac{1}{2}
   H_3\, G_4^{(0)}
  })=0
  \mathrlap{\,,}
\end{equation}
which is the WZ term of the M5-brane~\cite{BLNPST1997CovariantM5,CDAIPB2000,FSSM5}. 

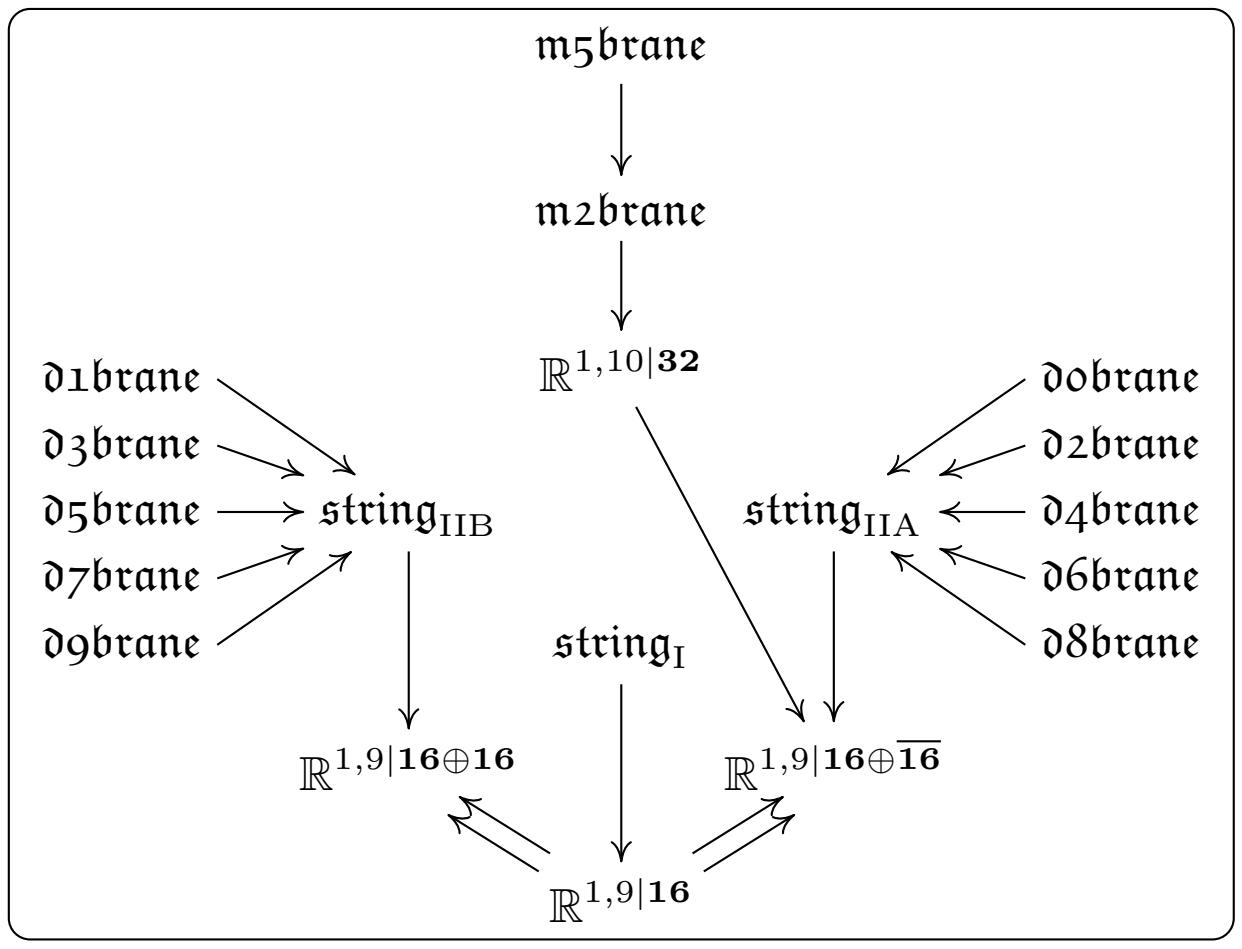
\begin{figure}[htbp]
\caption{\label{TheBraneBouquet}%
Fragment of the \emph{brane bouquet} (\cite{FSS15WZW,HS2018}, survey in \cite{FSS19,HSS2019RealADE}). Each single arrow is a (higher) extension of super $L_\infty$-algebras by one more form, which trivializes a brane WZ term, as $H_3$ in \cref{eq:m5}. (The double arrows are the inclusions of $\mathcal{N} = 1$ into $\mathcal{N} = 2$ super-spacetimes.) We complete the brane bouquet in \cref{CompleteBraneBouquet}.
}
\centering
\adjustbox{
  rndfbox=4pt
}{
$
  \begin{tikzcd}[
      column sep={40pt,between origins},
      row sep={12.5pt,between origins}
    ]
      &[14pt]&
      \mathfrak{m5brane}
      \ar[d]
      &&[14pt]
      \\[18.75pt]
      &&
      \mathfrak{m2brane}
      \ar[d]
      \\[18.75pt]
      \mathfrak{d1brane}
      \ar[ddr, start anchor=east]
      &&
      \mathbb{R}^{1,10\vert\mathbf{32}}
      \ar[dddddr]
      &&
      \mathfrak{d0brane}
      \ar[ddl, start anchor=west]
      \\
      \mathfrak{d3brane}
      \ar[dr, start anchor=east]
      &&&&
      \mathfrak{d2brane}
      \ar[dl, start anchor=west]
      \\
      \mathfrak{d5brane}
      \ar[r, start anchor=east]
      &
      \mathfrak{string}_{\mathrm{IIB}}
      \ar[ddd]
      &&
      \mathfrak{string}_{\mathrm{IIA}}
      \ar[ddd]
      &
      \mathfrak{d4brane}
      \ar[l, start anchor=west]
      \\
      \mathfrak{d7brane}
      \ar[ur, start anchor=east]
      &&&&
      \mathfrak{d6brane}
      \ar[ul, start anchor=west]
      \\
      \mathfrak{d9brane}
      \ar[uur, start anchor=east]
      &&
      \mathfrak{string}_{\mathrm{I}}
      \ar[dd]
      &&
      \mathfrak{d8brane}
      \ar[uul, start anchor=west]
      \\[12.5pt]
      &
      \mathbb{R}^{1,9\vert\mathbf{16}\oplus\mathbf{16}}
      &&
      \mathbb{R}^{1,9\vert\mathbf{16}\oplus\overline{\mathbf{16}}}
      \\[12.5pt]
      &&
      \mathbb{R}^{1,9\vert\mathbf{16}}
      \ar[ul, shift left=2pt]
      \ar[ul, shift right=2pt]
      \ar[ur, shift left=2pt]
      \ar[ur, shift right=2pt]
    \end{tikzcd}
$
}
\end{figure}

The lesson here is that cohomology detects only \emph{that} the square of $G_4^{(0)}$ is trivial, while the missing term is the flux \emph{which trivializes it} (cf.~\cref{CompleteBraneBouquet}):
\begin{equation}
 \label{eq:pattern}
 \begin{tabular}{r@{$\;\;\leftrightarrow\;\;$}l}
   branes found
   &
   classes of fluxes,
   \\
   branes missed
   &
   relations among classes.
 \end{tabular}
\end{equation}
In this way other missing branes have been recovered one by one, on successive higher extensions of superspace, growing the \emph{brane bouquet} of \cref{TheBraneBouquet}~\cite{CDAIPB2000,Sakaguchi2000IIB,FSS15WZW,HS2018}. (For other approaches see~\cite{Duff08,Duff22}, via near-horizon symmetries, and, following~\cite{DL90}, \cite{AB18,BB20,Osten21,OO26}, via duality-covariant worldvolume theories, which are bosonic and take the duality group as input.)

\paragraph
{Flux hierarchies}
At the same time, \cref{eq:m} has exactly the form of the duality-symmetric Bianchi identities of 11D supergravity~\cite{CJLP98b} (cf.~\cite[\S 3.1.3]{MiemiecSchnakenburg2006}). The forms $G_4^{(0)}$, $G_7^{(0)}$ are the flat-space \emph{avatars}~\cite{Survey} of the flux densities $G_4$, $G_7$. In general, the flux densities of supergravity and their magnetic duals satisfy such nonlinear Bianchi identities, whose coefficients are the structure constants of Lie brackets among the dual charges~\cite{CJLP98a,CJLP98b}. The resulting algebras have been recognized as positive halves of Borcherds superalgebras~\cite{HLJP,HJL,KP}, by matching them degree by degree: on superspace through degree 13 in type~IIA and degree 15 in type~IIB~\cite{GH11,HP}.

\begin{table}[t]
\caption{\label{tab:before}%
The \emph{higher gauge principle}~\cite[\S 3.3]{JSSW} on superspace unifies (\cref{UltimateBraneScan,CompleteBraneBouquet,UDuality}) what so far has been obtained independently.}
\centering
\large 
\begin{tblr}{
  colspec = {ccc},
  colsep = 9pt,
  rowsep = 3.5pt,
  column{1} = {font=\bfseries},
  row{1} = {font=\small\bfseries, rowsep=2pt},
  row{2,4} = {bg=black!9},
  hline{1,2,Z} = {.4pt},
  vline{2} = {.4pt},
}
 & so far & here
\\
$\substack{\text{Branes with} \\ \text{gauge fields}}$
&
$\substack{\text{one extension} \\ \text{at a time}}$
&
$\substack{\text{all at once,} \\ \text{provably complete}}$
\\
$\substack{\text{Flux} \\ \text{hierarchies}}$
&
$\substack{\text{matched up to} \\ \text{degree 13, 15}}$
&
$\substack{\text{all degrees,} \\ \text{all dimensions}}$
\\
$\substack{\text{U-duality}}$
&
$\substack{\text{after torus} \\ \text{reduction}}$
&
$\substack{\text{symmetry of} \\ \text{the hierarchy}}$
\\
$\substack{\text{Scalar} \\ \text{fields}}$
&
$\substack{\text{from the} \\ \text{reduced action}}$
&
$\substack{\text{choice of fluxes on} \\ \text{each tangent space}}$
\end{tblr}
\end{table}

\paragraph
{U-duality}
Upon reduction of 11D supergravity on an $n$-torus, the scalar fields take values in a coset $E_{n(n)}/K_n$~\cite{CJ79}, and the charges of momenta and wrapped branes fill multiplets of the exceptional group $E_{n(n)}$, known as the \emph{U-duality group}~\cite{HT} (reviews in~\cite{OP,dWN,Samtleben23}).%
\footnote{Strictly, U-duality is the discrete subgroup $E_{n(n)}(\mathbb{Z})$, which is expected to survive in the quantum theory~\cite{HT}. Over the real numbers, as here, one sees the full Lie group.}
Its maximal compact subgroup $K_n$ acts on the supercharges as an R-symmetry~\cite{dWN}. These symmetries are observed \emph{a posteriori}, in the reduced theory.

\paragraph
{One principle}
What has been missing is not a further input besides supersymmetry, but a finer analysis of its implications: The trivializing forms, such as $G_7^{(0)}$ in \cref{eq:m}, are to be retained as part of the data, as are the relations between these, and so on. This is the principle of \emph{higher structures}~\cite{JSSW,FSS19}, in physics the \emph{higher gauge principle}~\cite[\S 3.3]{JSSW}, familiar from the BRST complex, which retains higher gauge transformations as higher order ghosts instead of merely passing to gauge-equivalence classes.
On superspace, the relevant higher structures are \emph{super $L_\infty$-algebras}, dual to the ``FDAs'' of the supergravity literature~\cite[\S 2]{FSS15WZW} (reviews in~\cite{FSS19,CastellaniDAuria25}). 

In this form, we see in \cref{UltimateBraneScan,CompleteBraneBouquet,UDuality} that a single principle accounts for all of the above:
\begin{standout}
The branes and fluxes of supergravity are the minimal complete account, up to homotopy, of the Lorentz-invariant forms on flat superspace.
\end{standout}
Here homotopy is that of super $L_\infty$-algebras (``rationally''~\cite{FSS19,FSS2023CharacterMap}), before any global topology enters. No duality group, no reduction ansatz and no field content is put in by hand.%
\footnote{This is in contrast to exceptional generalised geometry~\cite{dWN,Hull07} and exceptional field theory~\cite{HS13} (review in~\cite{BB20}, further references in~\cite{GSS25-Exceptional}), which make the duality symmetry manifest before any reduction, but by taking the duality group, its representation and a section condition as their starting point. Here these are consequences (\cref{sec:particles}).}
The principle recovers the known structures (\cref{tab:before}), it shows them to be complete, and where they are not, first in five dimensions, it completes them (\cref{sec:five}). In the following we state these results, with the ideas of their proofs. The full proofs are given in~\cite{Scan}.

\section
{The Complete Brane Scan}
\label{sec:scan}

We consider the flat superspaces $\mathbb{R}^{1,d\vert\mathbf{32}}$ in all dimensions $D = 1+d \leq 11$, which retain all 32 supercharges of the eleven-dimensional one but only $D$ of its translations, and in addition that of type~IIB.%
\footnote{This goes all the way down to the superpoint, $D=0$, where ``Lorentz-invariant'' means invariant under $\psi \mapsto -\psi$.}

\paragraph
{The complete hierarchy}
Following the higher gauge principle, we classify the invariant forms not in ordinary but in nonabelian cohomology~\cite{FSS2023CharacterMap}. Concretely, start with the closed fluxes of the old brane scan. Whenever a product of the fluxes found so far, or a combination of products, is exact, adjoin one more flux which trivializes it, as $G_7^{(0)}$ in \cref{eq:m}. We call the result the \emph{complete hierarchy}.

One might expect this to call for new relations at every order, and for Bianchi identities of any polynomial degree, hence for an $L_\infty$-algebra with brackets of any arity. Our main result is that it does not: Only binary brackets appear, and everything is determined by the relations between \emph{pairs} of fluxes of the old brane scan. These define the \emph{universal coefficient $L_\infty$-algebra}%
\footnote{
We regard $\mathbb{Z}$-graded super-Lie algebras like Borcherds algebras \cref{eq:flux} as dg-Lie algebras with trivial differential, hence as $L_\infty$-algebras with only binary nonvanishing brackets. With actual fermionic superalgebraic aspects included these become super $L_\infty$-algebras, hence $\mathbb{Z} \times \mathbb{Z}_{/2}$-bigraded by both homological and super-degree. The algebra \cref{eq:flux} itself is all in even super-degree, since the primitive fluxes are.}
of super-fluxes:
\begin{equation}
 \label{eq:flux}
 \flux_D
 :=
 \mathrm{Free}_{\mathrm{sLie}}
 \Big(
 \substack{
   \text{charges dual to}
   \\
   \text{primitive fluxes}
 }
 \Big)
 \!\big/\!
 \Big(
 \substack{
   \text{brackets vanishing}
   \\
   \text{on flux relations}
 }
 \Big)
 \mathrlap{.}
\end{equation}
Here the \emph{primitive fluxes} are those of the old brane scan, and the \emph{flux relations} are the sums of products of pairs of these that are exact. Each independent relation thus yields one new charge, as a bracket of old ones, and iterated brackets account for the relations among relations.

For example in 11D, the only primitive flux is $G_4$. Its square is exact, so that the bracket of its dual charge $v_{\mathrm{M2}}$ with itself is a new charge, dual to $G_7$. The hierarchy ends there, by the Jacobi identity:
\begin{equation}
 \label{eq:flux11}
 \flux_{11}
 \,:\quad
 [v_{\mathrm{M2}}, v_{\mathrm{M2}}] = v_{\mathrm{M5}}
 \,,
 \quad
 [v_{\mathrm{M2}}, v_{\mathrm{M5}}] = 0
 \,.
\end{equation}
This is the \emph{M-theory gauge algebra}~\cite{CJLP98b,LLPS99,Sati2010I}. In type~IIA, on the other hand, the square of the D0-brane flux $F_2$ is not exact, so that \cref{eq:flux} sets the bracket $[v_{\mathrm{D0}}, v_{\mathrm{D0}}]$ to zero.

Dually, $\CE(\flux_D)$ is the algebra of polynomials in fluxes $F^i$, one of degree $n$ for each basis element of $\flux_D$ of degree $n-1$, with Bianchi identities
\begin{equation}
 \label{eq:relations}
 \diff F^i
 \;=\;
 \tfrac{1}{2}\,
 C^i{}_{jk}\,
 F^j F^k
 \mathrlap{\,,}
\end{equation}
where the $C^i{}_{jk}$ are the structure constants. For \cref{eq:flux11} these are the identities \cref{eq:m}.

\begin{theorem}[The complete brane scan]
\label[theorem]{UltimateBraneScan}
\samepage 
In every dimension $0 \leq D \leq 11$, including both type~II theories:
\begin{enumerate}
\item
The complete hierarchy of fluxes on flat superspace is classified by $\flux_D$ \cref{eq:flux}, through a homomorphism 
$\inlinetikzcd{
  \mu_D
  :
  \mathbb{R}^{1,d\vert\mathbf{32}}
  \ar[r]
  \&
  \flux_D
}$
of super $L_\infty$-algebras
which induces a quasi-isomorphism
\begin{equation}
 \label{eq:qi}
 \begin{tikzcd}[
   column sep=26pt
  ]
  \CE\bracket({\flux_D})
  \ar[
    r,
    "{\mu_D^\ast}",
    "\sim"{swap}
  ]
  &
  \CE\bracket({\R^{1,d|\mathbf{32}}})^{\Spin(1,d)}
  \mathrlap{\,.}
 \end{tikzcd}
\end{equation}
\item
For $D \geq 6$, $\flux_D$ is the positive Borcherds algebra~\textup{\cite{Borcherds88,Ray95}} of maximal supergravity \textup{\cite{GH11,Palmkvist12a}}. For $D = 5$ it is an extension thereof by one further charge \textup{(\cref{sec:five})}, and for $D \leq 4$ it is the positive Borcherds algebra built instead on the R-symmetry algebra \textup{(\cref{tab:branes})}.
\end{enumerate}
\end{theorem}

That \cref{eq:qi} is a quasi-isomorphism means that, up to homotopy, nothing is missing. That there are no linear terms in \cref{eq:relations} means that nothing is redundant. The components of $\mu_D$ are the avatars of the fluxes $F^i$, which may all be chosen bilinear in the spinors, as in \cref{eq:bilinears}.

\begin{proof}[Proof idea]
The relations between pairs of fluxes control all higher ones, since the invariant cohomology rings turn out to be \emph{Koszul}. This is why only binary brackets appear. The avatars are then found one after the other: The right-hand side of the next Bianchi identity \cref{eq:relations} is closed and contains four spinors, and all such invariant forms with vielbein legs are exact. For the proof see~\cite[\PfScan]{Scan}.
\end{proof}

By \cref{eq:qi} the maps $\mu_D$ are \emph{universal}: Any Lorentz-invariant system of fluxes, with Bianchi identities given by some $L_\infty$-algebra $\mathfrak{a}$, arises from $\mu_D$ by a map out of $\flux_D$, unique up to homotopy (cf.~\cite[\S 12]{FHT}), just as any gauge bundle arises from the universal one by a map to its classifying space:
\begin{equation}
  \label{eq:universal}
  \begin{tikzcd}[column sep=30pt]
    \mathbb{R}^{1,d\vert\mathbf{32}}
    \ar[
      r,
      "{
        \mu_D
      }"
    ]
    \ar[
      rr,
      uphordown,
      "{
        \mathrm{any}
      }"{description}
    ]
    &
    \flux_D
    \ar[
      r,
      dashed,
      "{ \exists }"
    ]
    &
    \mathfrak{a}
    \mathrlap{\,.}
  \end{tikzcd}
\end{equation}

\begin{table*}[t]
\caption{\label{tab:branes}%
The numbers of $p$-branes in the complete hierarchy, for all $p < D$, and for $p = 0$ in $D = 0$: fluxes of degree $p+2$, or equivalently WZ terms in the complete brane bouquet \cref{eq:bouquet}. For $0 \leq p \leq D-4$ each row is symmetric under electric-magnetic duality, $p \leftrightarrow D-4-p$. Bold: found already by the old brane scan. Blue: codimension two. $H_D$: R-symmetry. $G_D$: U-duality group (cf.~\cite[Table~1]{Samtleben23}). For $D \leq 5$ (below the line) the complete hierarchy has only $H_D$ as symmetry. Shown in gray are the conventional hierarchies, on which $G_D$ acts. For $D \leq 2$ these are infinite-dimensional in each degree. (For the computation of the numbers see~\cite[\PfNumbers]{Scan}.)}
\centering
\small
\newcommand{\conv}[1]{{\color{black!55}\footnotesize $#1$}}%
\begin{tblr}{
  colspec = {l *{10}{r} l l},
  colsep = 6.5pt,
  rowsep = 1.3pt,
  column{11} = {rightsep=20pt},
  row{1} = {belowsep=0pt},
  row{2} = {abovesep=0pt},
  row{3,5,7,9,12,13,16,17,20,21} = {bg=black!9},
  row{10,12,14,16,18,20} = {belowsep=0pt},
  row{11,13,15,17,19,21} = {abovesep=0pt},
  cell{4}{9} = {bg=blue!16},
  cell{5}{9} = {bg=blue!16},
  cell{6}{8} = {bg=blue!16},
  cell{7}{7} = {bg=blue!16},
  cell{8}{6} = {bg=blue!16},
  cell{9}{5} = {bg=blue!16},
  cell{10}{4} = {bg=blue!16},
  cell{11}{4} = {bg=blue!16},
  cell{12}{3} = {bg=blue!16},
  cell{13}{3} = {bg=blue!16},
  cell{14}{2} = {bg=blue!16},
  cell{15}{2} = {bg=blue!16},
  hline{1,3,10,Z} = {.4pt},
}
$D$ & \SetCell[c=10]{c} $p$-branes, $p=$ & & & & & & & & & & $H_D$ & $G_D$
\\
 & $0$ & $1$ & $2$ & $3$ & $4$ & $5$ & $6$ & $7$ & $8$ & $9$ & &
\\
$11$ &  &  & $\mathbf{1}$ &  &  & $1$ &  &  &  &  & $1$ & $1$ \\
$10\mathrm{A}$ & $\mathbf{1}$ & $\mathbf{1}$ & $1$ &  & $1$ & $1$ & $1$ & $1$ & $1$ & $2$ & $1$ & $\mathbb{R}^+$ \\
$10\mathrm{B}$ &  & $\mathbf{2}$ &  & $1$ &  & $2$ &  & $3$ &  & $6$ & $\mathrm{SO}(2)$ & $\mathrm{SL}(2)$ \\
$9$ & $\mathbf{3}$ & $2$ & $1$ & $1$ & $2$ & $3$ & $4$ & $5$ & $8$ &  & $\mathrm{SO}(2)$ & $\mathrm{GL}^+(2)$ \\
$8$ & $\mathbf{6}$ & $3$ & $2$ & $3$ & $6$ & $11$ & $18$ & $30$ &  &  & $\mathrm{U}(2)$ & $\mathrm{SL}(3){\times}\mathrm{SL}(2)$ \\
$7$ & $\mathbf{10}$ & $5$ & $5$ & $10$ & $24$ & $55$ & $120$ &  &  &  & $\mathrm{USp}(4)$ & $\mathrm{SL}(5)$ \\
$6$ & $\mathbf{16}$ & $10$ & $16$ & $45$ & $144$ & $456$ &  &  &  &  & $\mathrm{USp}(4)^2$ & $\mathrm{SO}(5,5)$ \\
$5$ & $\mathbf{27{+}1}$ & $27{+}1$ & $78$ & $351$ & $1755$ &  &  &  &  &  & $\mathrm{USp}(8)$ & \\
 & \conv{27} & \conv{27} & \conv{78} & \conv{351} & \conv{1755} &  &  &  &  &  &  & $E_{6(6)}$ \\
$4$ & $\mathbf{56}$ & $204$ & $1808$ & $21651$ &  &  &  &  &  &  & $\mathrm{U}(8)$ & \\
 & \conv{56} & \conv{133} & \conv{912} & \conv{8778} &  &  &  &  &  &  &  & $E_{7(7)}$ \\
$3$ & $\mathbf{120}$ & $1956$ & $69155$ &  &  &  &  &  &  &  & $\mathrm{SO}(16)$ & \\
 & \conv{248} & \conv{3876} & \conv{151373} &  &  &  &  &  &  &  &  & $E_{8(8)}$ \\
$2$ & $\mathbf{256}$ & $14671$ &  &  &  &  &  &  &  &  & $\mathrm{SO}(16)^2$ & \\
 & \conv{\infty} & \conv{\infty} &  &  &  &  &  &  &  &  &  & $E_{9(9)}$ \\
$1$ & $\mathbf{527}$ &  &  &  &  &  &  &  &  &  & $\mathrm{SO}(32)$ & \\
 & \conv{\infty} &  &  &  &  &  &  &  &  &  &  & $E_{10(10)}$ \\
$0$ & $\mathbf{528}$ &  &  &  &  &  &  &  &  &  & $\mathrm{SL}(32)$ & \\
 & \conv{\infty} &  &  &  &  &  &  &  &  &  &  & $E_{11(11)}$ \\
\end{tblr}
\end{table*}

\paragraph
{The complete brane bouquet}
On flat superspace itself, only the primitive fluxes are closed, hence WZ terms. The others become WZ terms on higher extensions of superspace, as $G_7^{(0)}$ does in \cref{eq:m5}. To see this for all of them, we grow the brane bouquet (\cref{TheBraneBouquet}) systematically: Extend superspace by \emph{potentials} for all its independent WZ terms of degree~2 (one new form trivializing each), then the result by potentials for all those of degree~3, and so on. Write $\widehat{\mathbb{R}}{}^{1,d\vert\mathbf{32}}_{<p}$ for the result once this is done for all $p'$-branes with $p' < p$. For instance, the top branch of the bouquet in \cref{TheBraneBouquet} is:
\begin{equation}
  \begin{tikzcd}[
    row sep=3pt
  ]
    \mathbb{R}
      ^{1,10\vert\mathbf{32}}
    =
    \widehat{\mathbb{R}}_{<2}
      ^{1,10\vert\mathbf{32}}
    \ar[
      r,
      <-
    ]
    &
    \underbrace{
    \widehat{\mathbb{R}}_{< 3}
      ^{1,10\vert\mathbf{32}}
    }_{
      \mathfrak{m2brane}
    }
    \ar[
      r,
      <-
    ]
    &
    \underbrace{
    \widehat{\mathbb{R}}_{< 6}
      ^{1,10\vert\mathbf{32}}
    }_{\mathfrak{m5brane}}
    \mathrlap{\,.}
  \end{tikzcd}
\end{equation}
\begin{theorem}[The complete brane bouquet]
\label[theorem]{CompleteBraneBouquet}
\interlinepenalty=10000 
The WZ terms of super $p$-branes on $\widehat{\mathbb{R}}{}^{1,d\vert\mathbf{32}}_{<p}$ are counted by $\flux_D$ \cref{eq:flux} in degree $p+1$:%
\begin{equation}
 \label{eq:bouquet}
 H^{p+2}
 \bracket({
   \CE\bracket({
     \widehat{\mathbb{R}}{}^{1,d\vert\mathbf{32}}_{<p}
   })^{\Spin(1,d)}
 })
 \;\cong\;
 \bracket({\flux_D})_{p+1}^{\ast}
 \,.
\end{equation}
They are the avatars of the fluxes $F^i$ of degree $p+2$, corrected by terms in the potentials as in \cref{eq:m5}.
\end{theorem}
\begin{proof}[Proof idea]
Each potential cancels against the flux which it trivializes. Once this is done for all fluxes of degree less than $p+2$, those of degree $p+2$ are closed, since the right-hand sides of their Bianchi identities \cref{eq:relations} involve only fluxes of lower degree. For the proof see~\cite[\PfBouquet]{Scan}.
\end{proof}

This makes the pattern \cref{eq:pattern} precise: Each relation gives a flux, and each flux, closed or not, becomes a WZ term on a higher extension of superspace. In type~IIA, the first step is the D0-brane, whose potential is the vielbein of the eleventh dimension~\cite[Prop.~13]{HS2018}.
If one extends instead by the string alone, as on the sides of \cref{TheBraneBouquet}, then for $p < D$ one finds, up to products, precisely the D-branes~\cite[\PfStringBranch]{Scan} (cf.~\cite{CDAIPB2000,Sakaguchi2000IIB}).

\paragraph
{Eleven dimensions}
Here the invariant classes were known before~\cite{MSX,Brandt,CGNR}. By \cref{CompleteBraneBouquet} and \cref{eq:flux11}, the brane bouquet grows no M-branes beyond the M5.

\paragraph
{Type IIA}
Here the old scan finds the D0-brane, $F_2^{(0)}$, and the string, $H_3^{(0)}$. Their product is exact, and everything else follows:%
\footnote{Our sign convention for $F_6$ is opposite to that in~\cite{GSIIA}.}
\begin{equation}
  \label{eq:IIA}
  \begin{aligned}
    \diff F_{2k+2}^{(0)}
      &=
    H_3^{(0)} F_{2k}^{(0)}
    \,,
    \\
    \diff H_7^{(0)}
      &=
    \tfrac{1}{2}
    F_4^{(0)} F_4^{(0)}
      -
    F_2^{(0)} F_6^{(0)}
    \,,
    \;\;\cdots
    \,.
  \end{aligned}
\end{equation}
Thus all the other D-branes and the NS5-brane arise from relations among the charges of the D0-brane and the string, and from relations among these.

But the hierarchy \cref{eq:IIA} never ends, while the avatars, with two spinors and at most $D$ vielbeins, all vanish above degree $D+2$. What then remains of a Bianchi identity is an identity among the lower fluxes. This may happen already in lower degree, as for the flux dual to the dilaton, for which $H_9^{(0)} = 0$ and hence~\cite[\PfVanishing]{Scan}
\begin{equation}
 \label{TheDualDilatonIdentity}
  H_3^{(0)} H_7^{(0)}
  +
  \tfrac{1}{2}
  F_4^{(0)} F_6^{(0)}
  -
  \tfrac{3}{2}
  F_2^{(0)} F_8^{(0)}
  \;=\;
  0
  \mathrlap{\,.}
\end{equation}
In conclusion:
\begin{standout}
Above degree $D+2$, the elements of the complete hierarchies are neither branes nor fields, but identities among the lower fluxes, which completeness requires just as much.
\end{standout}

\section
{The Tensor Hierarchy from\texorpdfstring{\\*}{} Half-BPS Particles}
\label{sec:particles}

Below ten dimensions, the old brane scan with 32 supercharges finds nothing but 2-forms $\overline\psi M \psi$, without vielbein legs: the WZ terms of \emph{particles}, whose charges are the momenta along the internal torus and the winding modes of branes around it. By \cref{UltimateBraneScan} this means that:
\begin{standout}
Below ten dimensions, every string, membrane and higher brane arises from relations among particle charges.
\end{standout}

\paragraph
{Half-BPS conditions}
For $6 \leq D \leq 9$ the particle charges are the internal momenta $P_i$ and the winding modes $Z_{ij}$, $Z_{ijklm}$ of M2- and M5-branes,
\begin{equation}
 \label{eq:charges}
 P_i {=} \overline\psi\,\Gamma_i\psi
 ,\;
 Z_{ij} {=} \overline\psi\,\Gamma_{ij}\psi
 ,\;
 Z_{ijklm} {=} \overline\psi\,\Gamma_{ijklm}\psi
 \mathrlap{\,,}
\end{equation}
and all their relations are those of the M2- and the M5-brane \cref{eq:m}, evaluated along the internal directions~\cite[\PfInternal]{Scan}:
\begin{subequations}
 \label{eq:internal}
 \begin{align}
   \label{eq:internalM2}
   P^i Z_{ij} &\simeq 0
   \,,
   \\
   \label{eq:internalM5}
   P^i Z_{ijklm} &\simeq 3\, Z_{[jk} Z_{lm]}
   \mathrlap{\,,}
 \end{align}
\end{subequations}
where ``$\simeq$'' means equality up to exact forms. These are exactly the conditions for a particle state to be half-BPS~\cite{OP} (cf.~\cite[\S 4]{Pioline10}), found here as relations between forms on superspace.

Each component of \cref{eq:internal} is trivialized by one 3-form flux and hence gives one species of strings:
\begin{equation}
 \label{eq:halfBPS}
 \bracket\{{
   \substack{
     \text{relations among}
     \\
     \text{particle charges}
   }
 }\}
 \;=\;
 \bracket\{{
   \substack{
     \text{half-BPS}
     \\
     \text{conditions}
   }
 }\}
 \;\cong\;
 \bracket\{{
   \substack{
     \text{species of}
     \\
     \text{strings}
   }
 }\}
 \mathrlap{\,.}
\end{equation}
In $D = 9$, the two components $P_1 Z_{12} \simeq 0 \simeq P_2 Z_{12}$ of \cref{eq:internalM2} give the two strings that descend from the F1/D1-doublet of type~IIB. In general, the $2, 3, 5, 10$ components of \cref{eq:internal} for $D = 9, 8, 7, 6$ form the string multiplets of U-duality~\cite{OP}.

\paragraph
{From particles to higher branes}
The relations among the strings and particles then give the membranes, and so on. In nine dimensions this can be done by hand: Let $v_1$, $v_2$, $w$ be the charges in $\flux_9$ dual to $P_1$, $P_2$, $Z_{12}$. Since $P_1 Z_{12} \simeq 0 \simeq P_2 Z_{12}$ \cref{eq:internalM2} are the only relations, the only nonvanishing brackets among these are $[v_1, w]$ and $[v_2, w]$. By the Jacobi identity the only triple bracket is then $[v_1, [v_2, w]] = - [v_2, [v_1, w]]$. So the first $p$-branes are the following (cf.~\cite[\PfNine]{Scan}):
\begin{equation}
  \label{eq:nine}
  \begin{array}{c|c|l}
    p
    &
    \text{charges}
    &
    \text{in 11 dimensions}
    \\[2pt]
    \hline
    0
    &
    v_1,\; v_2,\; w
    \rule{0pt}{11pt}
    &
    \text{momenta, M2 on both circles}
    \\[2pt]
    1
    &
    [v_1, w],\; [v_2, w]
    &
    \text{M2 on one circle}
    \\[2pt]
    2
    &
    [v_1, [v_2, w]]
    &
    \text{M2}
    \\[2pt]
    3
    &
    [[v_1, w], [v_2, w]]
    &
    \text{M5 on both circles}
  \end{array}
\end{equation}
These are the numbers $3, 2, 1, 1$ in \cref{tab:branes}. The bracket with the momentum along a circle unwraps the membrane from this circle, and the bracket of the two strings gives the first brane that descends from the M5.

\paragraph
{Tensor hierarchy and section condition}
The relations \cref{eq:internal} reproduce two structures that so far have been found or imposed by other means:
\begin{enumerate}
\item
That the vector fields, under which the particles are charged, generate all higher form fields in this way is familiar from the \emph{tensor hierarchy} of gauged supergravity~\cite{dWNS08}. Before gauging, its form fields are known to be encoded in the Borcherds algebras of \cref{UltimateBraneScan}~\cite{Palmkvist12a,HP}.%
\footnote{This is shown for $4 \leq D \leq 7$ in~\cite{Palmkvist12a}. In $D = 9$ the Borcherds algebra has one more doublet of top-forms than the tensor hierarchy~\cite{FMOTL11}.}
\item
\emph{Exceptional field theory}~\cite{BB20} extends spacetime by one coordinate for each particle charge, as in the first stage of the bouquet above (cf.~\cite[\S 4]{dWN}, \cite{Bandos17}), and imposes on the derivatives along these its \emph{section condition}, which is just \cref{eq:internal}, with derivatives in place of charges.
\end{enumerate}
In both cases three inputs are needed (cf.~\cite[\S 2]{Palmkvist12a}): the duality group, its representation on the particle charges, and a quadratic constraint on these, which is complementary to the relations of the Borcherds algebra~\cite{CP}. Here all three are outputs: The first will be \cref{UDuality}, the second are the charges \cref{eq:charges}, and the third are the half-BPS conditions \cref{eq:internal}. In summary, down to six dimensions:
\begin{standout}
The half-BPS conditions on the particle charges generate the tensor hierarchy and give the section condition its form. They follow from supersymmetry alone.
\end{standout}

The match with the tensor hierarchy can be seen in \cref{tab:branes}: For $D \geq 6$, the branes of codimension two are as many as the dimension of the U-duality group $G_D$, as they should be, since their $(D-2)$-form potentials are dual to its conserved currents. Those of codimension one and zero match the known deformations and top-forms of maximal supergravity~\cite{RW07,BDBN07,dWNS08}.%
\footnote{Only some of the charges in these multiplets are carried by half-BPS branes~\cite{BRR13}.}

\section
{U-Duality}
\label{sec:uduality}

The complete hierarchies have as evident symmetries the R-symmetries $H_D$: the transformations of the supercharges that commute with the Lorentz group and preserve the vielbein (cf.~\cite[\S 2]{HS2018}). They act on both sides of \cref{eq:qi}, and $\mu_D$ may be chosen to respect this action. But the hierarchy may have more symmetries than superspace has: all the transformations of the primitive fluxes which preserve their pairwise relations. Down to six dimensions, these turn out to be just the U-duality transformations:

\begin{theorem}[U-duality]
\label[theorem]{UDuality}
The connected symmetry group of $\flux_D$ is as follows \textup{(cf.~\cref{tab:branes})}, up to finite covers and up to the rescaling of superspace \textup{(the ``trombone''~\cite{LDS09})}:
\begin{enumerate}
\item
For $D \geq 6$ it is the U-duality group $G_D$ of maximal supergravity, with maximal compact subgroup $H_D$.
\item
For $D = 5$ it is only $H_5 = \mathrm{USp}(8)$, but it becomes $E_{6(6)}$ once a single extra charge is discarded \textup{(\cref{sec:five})}.
\item
For $D = 4$ it is only $H_4 = \mathrm{U}(8)$, but it becomes $E_{7(7)}$ once only $133$ of the $204$ relations between the $56$ charges are retained.
\item
For $D = 3$ it is only $H_3 = \mathrm{SO}(16)$, but there is a canonical map to the conventional hierarchy of $E_{8(8)}$, compatible with this symmetry.
\item
For $D \leq 2$ it is only $H_D$.
\end{enumerate}
\end{theorem}
\begin{proof}[Proof idea]
A symmetry of $\flux_D$ is a linear transformation of the primitive charges which preserves their relations. For instance in $D = 9$, the relations $P_i Z_{12} \simeq 0$ \cref{eq:internalM2} are preserved only by the linear transformations of the $P_i$ and the rescalings of $Z_{12}$. Up to the trombone, these form $\mathrm{GL}^+(2)$. For the proof see~\cite[\PfUDuality]{Scan}.
\end{proof}

This theorem shows that U-duality follows from the one principle: What is observed \emph{a posteriori}, after torus reduction, appears here as the symmetry of the relations among charges in the given super-dimension $(D\vert\mathbf{32})$.

\paragraph
{What singles out $E_{7(7)}$}
In four dimensions the $56$ charges are $28$ electric and $28$ magnetic ones, with their Dirac pairing. Supersymmetry gives $204$ relations between them, invariant under the R-symmetry $\mathrm{U}(8)$. Of these, the conventional hierarchy retains only $133$:
the half-BPS conditions on the particles~\cite[\S 5.9]{OP}, as in \cref{eq:internal} for $D \geq 6$. The choice is also singled out by its symmetry~\cite[\PfESeven]{Scan}:
\begin{standout}
Among all $\mathrm{SU}(8)$-invariant choices of relations there is, up to R-symmetry, just one which enlarges the symmetry and preserves the Dirac pairing. Its symmetry is $E_{7(7)}$.
\end{standout}

\paragraph
{Scalar fields}
While the group $G_D$ acts on the hierarchy, only its subgroup $H_D$ comes from superspace. Therefore the universal super-flux $\mu_D$ is not unique for $D \geq 6$: With any $g \in G_D$, the composite
\begin{equation}
  \label{eq:gmu}
  \begin{tikzcd}[column sep=26pt]
    \mathbb{R}
      ^{1,d\vert\mathbf{32}}
    \ar[
      r,
      "{ \mu_D }"
    ]
    &
    \flux_D
    \ar[
      r,
      "{ g }",
      "{ \sim }"{swap}
    ]
    &
    \flux_D
  \end{tikzcd}
\end{equation}
is another one, which is related to $\mu_D$ by a symmetry of superspace precisely if $g \in H_D$. In fact, this accounts for all of them:

\begin{corollary}[Scalar manifolds]
\label[corollary]{ScalarManifolds}
Up to symmetries of superspace:%
\footnote{We consider super-fluxes that are bilinear in the spinors, identified if related by a homotopy or by an automorphism of superspace commuting with the Lorentz group. The statement is for connected components, in $D = 3$ for that of the canonical map.}
\begin{enumerate}
\item
For $D \geq 6$, the universal super-fluxes constitute the scalar manifold of maximal supergravity~\textup{\cite{CJ79}}:
\begin{equation}
 \label{eq:coset}
 \bracket\{{
   \text{universal super-fluxes}
 }\}
 _{/\sim}
 \;\cong\;
 G_D/H_D
 \mathrlap{\,.}
\end{equation}
\item
For $D = 5, 4, 3$ the same holds for the nondegenerate super-fluxes with values in the conventional hierarchies. These constitute $E_{6(6)}/\mathrm{USp}(8)$, $E_{7(7)}/\mathrm{SU}(8)$ and $E_{8(8)}/\mathrm{SO}(16)$, up to finite quotients.
\end{enumerate}
\end{corollary}
\begin{proof}[Proof idea]
By \cref{eq:universal}, any two universal super-fluxes differ by an automorphism of $\flux_D$. By \cref{UDuality} these form $G_D$, up to the rescaling of superspace. For the proof see~\cite[\PfScalars]{Scan}.
\end{proof}

\paragraph
{Towards $E_{11}$}
For $D \geq 6$ and all $p < D$, the numbers in \cref{tab:branes} are exactly those of the form potentials predicted by $E_{11}$~\cite{RW07,BDBN07}, including the deformations and top-forms. For $D = 5, 4, 3$ it is the conventional hierarchies which agree with $E_{11}$. For $D = 5, 4$ these are smaller than the complete ones, as they omit charges or relations that supersymmetry implies.

For $D = 3$ they are larger, for another reason. In every dimension, the fluxes of the branes of codimension two are dual to the conserved currents of $G_D$. But on flat superspace only the compact currents are seen, those of $H_D$~\cite[\PfCurrents]{Scan} (cf.~\cite[\S 2]{dWN}), while the others come with the spin-$\tfrac12$ fields. For $D \geq 4$ the latter still appear in the complete hierarchy, with vanishing avatar as in \cref{TheDualDilatonIdentity}, because the relations among the lower fluxes require them. But in $D = 3$ these branes are the particles, which generate the hierarchy. Hence of the $248 = 120 + 128$ particle charges of $E_{8(8)}$ (cf.~\cite[(5)]{GSS25-Exceptional}), only the $120$ appear~\cite[\S 2]{dWN}, which couple to the gravitino~\cite{NS01}.

The same happens in $D = 2, 1, 0$, where the particle charges of $E_{9(9)}$~\cite{SW07} and of the conjectured $E_{10(10)}$ and $E_{11(11)}$~\cite{DHN,West,West03} form infinite-dimensional multiplets. The R-symmetry subgroups $K(E_n)$ of these groups act on the 32 supercharges only through $\mathrm{SO}(16)^2$, $\mathrm{SO}(32)$ and $\mathrm{SL}(32)$~\cite{West03,DKN,KN21}. These are exactly the symmetries $H_D$ found here, and they come with only $256$, $527$ and $528$ charges (cf.~\cite[\S 2]{dWN}). The last are those of the M-algebra~\cite{dAGIT,Sezgin,GSS2026HiddenMGroup}, where these symmetries act~\cite{GSS25-Exceptional}.

\section
{Beyond the Tensor Hierarchy}
\label{sec:five}

So far, the higher gauge principle has reproduced structures that were found before by other routes. In five dimensions it yields, for the first time, more than the conventional hierarchies contain: one further particle.

\paragraph
{The extra particle}
In $D=5$, the five-index bilinear in \cref{eq:bilinears} may have \emph{all} its indices along spacetime. Besides the $27$ particle charges \cref{eq:charges}, which form the fundamental multiplet of $E_{6(6)}$, this gives one more:
\begin{equation}
  \label{eq:K}
  K \;=\; \overline\psi\,\Gamma_{01234}\,\psi
  \mathrlap{\,.}
\end{equation}
This is the singlet central charge of the 5D maximal supersymmetry algebra. As stressed by Hull, no gauge field of supergravity couples to it~\cite[\S 3]{Hull00}, \cite[\S\S 4--5]{Hull22} (cf. also~\cite[\S\S 2, 4]{dWN}). Nor is $K$ seen by torus reduction: From $D = 6$ this gives $16$ particles, $10$ wrapped strings and one momentum, hence only the other $27$ charges.

\paragraph
{A sixth dimension}
What does $K$ mean? Recall that the potential of the D0-brane is the vielbein of the eleventh dimension. In the same way, each of the following particles, in $D = 9$ and in $D = 5$, extends superspace by one dimension:
\begin{equation}
  \label{eq:chiral}
  \begin{tikzcd}[
    column sep=19pt,
    row sep=4pt
  ]
    \mathbb{R}^{
      1,9\vert\mathbf{16}\oplus\overline{\mathbf{16}}
    }
    \ar[r, "{ P_i }"]
    &
    \mathbb{R}^{1,8\vert\mathbf{32}}
    \ar[r, <-, "{ Z_{12} }"]
    &
    \mathbb{R}^{
      1,9\vert\mathbf{16}\oplus\mathbf{16}
    }
    \\
    \mathbb{R}^{1,5\vert(2,2)}
    \ar[r, "{ P_i }"]
    &
    \mathbb{R}^{1,4\vert\mathbf{32}}
    \ar[r, <-, "{ K }"]
    &
    \mathbb{R}^{1,5\vert(4,0)}
    \mathrlap{\,.}
  \end{tikzcd}
\end{equation}
The momenta $P_i$ lead to the superspace of type~IIA and to that of $(2,2)$-supersymmetry in six dimensions, hence back up to eleven dimensions. But the wrapped membrane $Z_{12}$ leads to the chiral superspace of type~IIB~\cite[Prop.~2.14]{FSS18TDuality}, and $K$ leads to that of $(4,0)$-supersymmetry. These two are the only particle charges below ten dimensions which are invariant under the R-symmetry~\cite[\PfSixth]{Scan}. Hence:
\begin{standout}
The extra particle in five dimensions opens a sixth one, with $(4,0)$-supersymmetry, just as the wrapped membrane in nine dimensions opens the tenth one of type~IIB.
\end{standout}
That $K$ becomes the momentum along a sixth dimension is part of Hull's conjecture on a $(4,0)$-superconformal strong coupling limit of 5D supergravity~\cite{Hull00,Hull22} (cf.~\cite{BHHS21}). On flat superspace, this dimension appears without conjecture.

\paragraph
{The extra string}
Completeness relates $K$ to the other charges. While these satisfy $27$ half-BPS conditions among themselves~\cite[\S 5.9]{OP}, there is now one further relation~\cite[\PfFive]{Scan}:
\begin{equation}
  \label{eq:fiveidentity}
  K^2
  \simeq
  P_i P^i
  +
  \tfrac{1}{2} Z_{ij} Z^{ij}
  +
  \tfrac{1}{5!} Z_{ijklm} Z^{ijklm}
  \mathrlap{\,.}
\end{equation}
The difference of the two sides is the differential of twice the 3-form $(\overline\psi\,\Gamma_a\psi)\, e^a$. This 3-form is the avatar of the flux $H_3^K$ of one further string, just as $K$ is that of the 2-form flux $F_2^K$ of the extra particle, with Bianchi identities
\begin{equation}
  \label{eq:fiveCE}
  \diff F_2^K = 0
  \,,
  \quad
  \diff H_3^K
  =
  \tfrac{1}{2}
  \bracket({
    F_2^K F_2^K
    -
    {\textstyle\sum_{\alpha=1}^{27}}
    F_2^\alpha F_2^\alpha
  })
  \,,
\end{equation}
where $F_2^\alpha$ are the fluxes of the $27$ other particles, normalized as in \cref{eq:fiveidentity}. The sum over these is invariant only under $\mathrm{USp}(8) \subset E_{6(6)}$. This is how $K$ reduces the U-duality symmetry to the R-symmetry (\cref{UDuality}).

The charge dual to $K$ has a nonvanishing bracket only with itself, and this is the charge of the extra string. So nothing further arises from it, and hence the two hierarchies for $D = 5$ in \cref{tab:branes} agree for all $p \geq 2$.

On further reduction, the $28$ particles and the $28$ wrapped strings give exactly the $56$ charges of $E_{7(7)}$ in $D = 4$~\cite[\PfPartner]{Scan}. Here $K$ becomes the magnetic charge of the Kaluza--Klein photon~\cite{Hull22}, and the winding of its string becomes the electric one, namely the momentum along the circle.

\paragraph
{Beyond half-BPS conditions}
Down to six dimensions, the relations among the particle charges are exactly the half-BPS conditions. From five dimensions on down, supersymmetry implies more: $28 = 27 + 1$ relations in $D = 5$, and $204 = 133 + 71$ in $D = 4$.%
\footnote{The relation \cref{eq:fiveidentity} between forms on superspace is not a half-BPS condition on the charges of a given state: States which carry $K$ alone are expected to be half-BPS~\cite{Hull22}.}
The conventional hierarchies, on which various formulations of supergravity are based~\cite{RSW,BKS,BBO}, retain only the half-BPS conditions.

\section
{Supergravity from\texorpdfstring{\\*}{} Super-Tangent Spaces}
\label{sec:dynamics}

The flat superspaces considered so far are the \emph{super-tangent spaces} of curved super-spacetimes: the first-order infinitesimal neighborhoods of their points. Through these, our classification controls the dynamics of supergravity on \emph{curved} superspace.

\paragraph
{The origin of the scalar moduli}
Consider a curved super-spacetime $X$ with supercoframe $(E,\Psi)$. Whatever the precise form of its torsion constraint, on each super-tangent space it reduces to \cref{eq:torsion} (cf.~\cite[\S 2.1]{HP}):
\begin{equation}
  \label{eq:torsionconstraint}
  \diff E^a
  \;=\;
  \overline\Psi\,\Gamma^a \Psi
  +
  \bracket({
    \substack{
      \text{terms with at most}
      \\
      \text{one factor of $\Psi$}
    }
  })
  \mathrlap{\,.}
\end{equation}

Let $F^s$ be super-flux densities on $X$ with at most two factors of the gravitino $\Psi$, as in supergravity, and sort their Bianchi identities \cref{eq:relations} by the number of these factors.
At leading order, $\Psi^4$, only the first term in \cref{eq:torsionconstraint} contributes. This says that the part of $F^s$ quadratic in $\Psi$ is, on each super-tangent space, a system of fluxes on flat superspace. Whichever Bianchi identities one may want to impose, such systems are classified by \cref{eq:universal}, and for the hierarchies of \cref{sec:uduality} by \cref{ScalarManifolds}. Therefore~\cite[\PfCurved]{Scan}%
\footnote{Assuming that this part is Lorentz-invariant and nondegenerate, and up to exact terms.}
\begin{equation}
  \label{eq:superflux}
  F^s
  =
  F
  +
  (\text{terms linear in $\Psi$})
  +
  V \!\cdot\! F^{(0)}(E,\Psi)
  \,.
\end{equation}
Here $F$ is the ordinary flux density, up to terms quadratic in the spin-$\tfrac12$ fields, and $F^{(0)}$ is its avatar evaluated on the coframe. The terms linear in $\Psi$, which contain the spin-$\tfrac12$ fields as well, are not determined at this order. The only freedom in the last term is the factor $V$, an element of $G_D/H_D$ at each point of spacetime, acting as in \cref{eq:gmu} (for $3 \leq D \leq 5$: on the conventional hierarchy).

Applied to each super-tangent space of a curved super-spacetime, \cref{ScalarManifolds} thus reveals:
\begin{standout}
The scalar fields of maximal supergravity are the choice of super-flux on each super-tangent space.
\end{standout}

For example:
\begin{enumerate}[beginpenalty=10000] 
\item
In $D = 11$ there is no such choice, and simply $G_4^s = G_4 + G_4^{(0)}$, $G_7^s = G_7 + G_7^{(0)}$ (cf.~\cite[(8)]{GSS11}).
\item
In type~IIA, $V \in \mathbb{R}^+$ is the dilaton $\Phi$, which multiplies the avatars of $F_2, H_3, F_4, F_6, H_7$ by $\Phi^{-1}, \Phi, 1, \Phi, 1$~\cite[Thm.~3.4]{GSIIA}.
\item
In $D = 9$, $V$ is a $\mathrm{GL}^+(2)$-matrix up to local $\mathrm{SO}(2)$~\cite[(175)]{Survey}.
\end{enumerate}

\paragraph
{The role of the dual graviton}
\cref{UltimateBraneScan} was obtained in each dimension separately, without reference to eleven dimensions. How does it compare to torus reduction? Reducing $\flux_{11}$ on an $n$-torus yields the components of $G_4$ and $G_7$, along with the field strengths of $n$ Kaluza--Klein photons. But it does not yield the magnetic duals of these photons, which are components of the dual graviton~\cite{Hull01,West} and hence not among the fluxes \cref{eq:m}.
Yet the complete hierarchy contains them: Compared to the reduction, for $D = 11 - n \geq 6$ and from degree two on, $\flux_D$ has~\cite[\PfGraviton]{Scan}
\begin{equation}
  \label{eq:dualgraviton}
  \begin{array}{ll}
    \text{the same fluxes}
    &
    \text{in degree $< D-2$,}
    \\[2pt]
    \text{$n$ more fluxes}
    &
    \text{in degree $D-2$.}
  \end{array}
\end{equation}
The latter are exactly these magnetic duals. In type~IIA the reduction gives $F_2$, $H_3$, $F_4$, $F_6$, $H_7$, and the next element of \cref{eq:IIA} is $F_8$, the dual of $F_2$. Hence supersymmetry alone finds the first components of the dual graviton, and from there on the complete hierarchies go beyond the reduction of 11D supergravity.

\paragraph
{Bianchi identities as field equations}
Recall that the equations \cref{eq:m} say that $G_4^{(0)}$ and $G_7^{(0)}$ constitute the map $\mu_{11}$ from flat superspace to $\flux_{11}$. In the same way, the super-flux densities of 11D supergravity, on a curved super-spacetime $X$, constitute a map~\cite[(47)]{GSS11}
\begin{equation}
  \label{eq:curvedmap}
  \begin{tikzcd}[
    column sep=42pt
  ]
    T X
    \ar[
      r,
      "{ (G_4^s,\, G_7^s) }"
    ]
    &
    \flux_{11}
    \mathrlap{\,,}
  \end{tikzcd}
\end{equation}
whose leading order on each super-tangent space is $\mu_{11}$. The rest is dynamics~\cite[Lem.~3.2--3.3]{GSS11}:
\begin{equation}
  \label{eq:orders}
  \begin{array}{c|l}
    \Psi^4
    &
    \diff G_7^{(0)} = \tfrac{1}{2} G_4^{(0)} G_4^{(0)}
    \;\;\text{(flat superspace)}
    \\[3pt]
    \Psi^2
    &
    G_7 = \star\, G_4
    \;\;\text{(duality)}
    \\[3pt]
    \Psi^1
    &
    \text{superfields fixed on spacetime (rheonomy)}
    \\[3pt]
    \Psi^0
    &
    \diff\, G_7 = \tfrac{1}{2} G_4\, G_4
    \;\;\text{(field equation)}
  \end{array}
\end{equation}
while the order $\Psi^3$ constrains the gravitino field strength. With this, the gravitational Bianchi identities imply the Rarita--Schwinger and the Einstein equations~\cite[Lem.~3.8--3.9]{GSS11}:
\begin{equation}
  \label{eq:EoM}
  \bracket\{{
    \begin{array}{@{}c@{}}
      \text{\small super-fluxes satisfying}
      \\[-1pt]
      \text{\small Bianchi identities}
    \end{array}
  }\}
  \;\Leftrightarrow\;
  \bracket\{{
    \begin{array}{@{}c@{}}
      \text{\small solutions of}
      \\[-1pt]
      \text{\small supergravity}
    \end{array}
  }\}
  \mathrlap{\,.}
\end{equation}
This equivalence is a theorem in eleven dimensions~\cite[Thm.~3.1]{GSS11}, in type~IIA~\cite[Thm.~3.4]{GSIIA} and in $D=9$~\cite[Prop.~3.25]{Survey}. (In the latter two cases the form of the super-fluxes, including the dilatino terms, is determined by reduction from eleven dimensions, and the fluxes of the Kaluza--Klein photons are assumed to be integral.) The argument passes to the further torus reductions~\cite[\S 3.2.3]{Survey}. For type~IIB see~\cite{GST}. (That already the torsion constraint implies the field equations of 11D supergravity is a classical insight~\cite{CF,BH,Howe97}.) In this sense, \emph{the fluxes on flat superspace, with their Bianchi identities, preconfigure the equations of motion of supergravity}.

\paragraph
{The characteristic $L_\infty$-algebra}
The field equations of supergravity are thus encoded in a coefficient $L_\infty$-algebra: its \emph{characteristic $L_\infty$-algebra}~\cite[\S 3]{SS24Flux}, \cite[Def.~3.2]{SS26HGT}.
In the above cases it is the torus reduction of $\flux_{11}$, which is the quotient of $\flux_D$ by the dual graviton and what lies beyond. Therefore all super-fluxes with values in $\flux_D$ solve the field equations, if they are of the form in the above theorems, while the converse, lifting the solutions to all of $\flux_D$, remains open.

So far, this algebra had to be read off from supergravity theories that were constructed by other means. Now the logic is reversed: The construction of supergravity is reduced to finding its characteristic $L_\infty$-algebra, and this is what \cref{UltimateBraneScan} provides:%
\footnote{For $D = 5, 4, 3$, the known supergravity theories instead correspond to the conventional hierarchies (\cref{sec:five}).}
\begin{standout}
Supersymmetry determines the characteristic $L_\infty$-algebra of supergravity, and completes it to $\flux_D$.
\end{standout}

\section
{Conclusion}

What are the Lorentz-invariant forms on flat superspace, up to homotopy? For 32 supercharges, in all dimensions $D \leq 11$, we have answered this question completely. In one algebraic structure, the answer contains what was known of maximal supergravity by separate routes: its branes, including those with gauge fields, its flux hierarchies, U-duality symmetries and scalar manifolds. None of these was put in by hand. And it contains more: components of the dual graviton and, in five dimensions, one further particle, which opens a sixth dimension with $(4,0)$-supersymmetry.

This points beyond supergravity. The Bianchi identities of its fluxes, which encode the field equations, need no longer be read off from the theory: They are determined by superspace. What a global completion still needs is a flux quantization law: a classifying space whose rational homotopy reproduces these identities~\cite{SS24Flux,Survey}. In eleven dimensions this is that of the 4-sphere~\cite{Sati18,FSS20}, in type~IIA that of its minimal cyclification~\cite[Thm.~3.1]{GSS26}. M-theory should be among the completions of this kind.

\begin{acknowledgments}
This work was funded by \textit{Tamkeen UAE} under the
\textit{Abu Dhabi Research Institute Grant} \texttt{CG008}.
\end{acknowledgments}

\renewcommand{\bibsection}{%
  \par\addvspace{12pt}%
  \noindent\hfil\rule{.5\columnwidth}{.4pt}\hfil\par
  \nobreak\addvspace{8pt}%
}
\bibliography
{references}

\end{document}